\documentclass[
reprint,
amsmath,amssymb,
aps,prb
]{revtex4-2}

\usepackage{graphicx}
\usepackage{dcolumn}
\usepackage{bm}
\usepackage{comment}
\usepackage{xcolor}

\usepackage[
    colorlinks=true,
    linkcolor=black,
    citecolor=black,
    urlcolor=blue
]{hyperref}

\begin{document}

\preprint{APS/123-QED}

\title{Anomalous domain coarsening with interfacial singularities in a spinor Bose–Einstein condensate}

\author{Ryuta Ito$^{1}$}
\email{ryutaito.omu@gmail.com}
\author{Hiromitsu Takeuchi$^{1,2}$}
\email{takeuchi@omu.ac.jp}
\affiliation{
$^1$ Department of Physics, Osaka Metropolitan University, 3-3-138 Sugimoto, Osaka 558-8585, Japan \\
$^2$ Department of Physics, Nambu Yoichiro Institute of Theoretical and Experimental Physics (NITEP), Osaka Metropolitan University, 3-3-138 Sugimoto, Osaka 558-8585, Japan
}

\date{\today}


\begin{abstract}

Domain coarsening following phase transitions accompanied by spontaneous symmetry breaking is classified into various universality classes characterized by the dynamic exponent $z$. 
Recent studies have shown that quantum fluid mixtures undergoing phase separation exhibit the same universality class as classical fluid mixtures, characterized by $z = 3/2$. 
We show that a ferromagnetic spin-1 Bose-Einstein condensate can exhibit a different dynamic exponent, $z=1.64(1)$, in the presence of interfacial singularities.
Such singularities are generated by the quantum Kelvin-Helmholtz instability recently observed by an experimental group at KAIST on magnetic domain walls.
Our numerical simulations clearly demonstrate that the dynamic scaling hypothesis holds even for the non-equilibrium dynamics of spatial domain patterns including these singularities.
This fact suggests a different universality class beyond the conventional phase ordering kinetics.

\end{abstract}

\maketitle

{\it Introduction.---}
A phase transition accompanied by spontaneous symmetry breaking gives rise to
a non-equilibrium time evolution of characteristic spatial patterns in the order parameter field in multi-dimensional systems, obeying universally the dynamic scaling hypothesis~\cite{Bray1994a}.
The late-time dynamics is characterized by a length scale which grows with time as $l(t)\propto t^{1/z}$, where $z$ is the dynamic exponent~\cite{Bray1994a}. 
The dynamic scaling hypothesis empirically states that the spatial patterns have statistical similarities: 
correlation functions and structure factors at different times collapse onto time-independent scaling functions after appropriate rescaling by $l$. 
The exponent $z$ is a key quantity in characterizing universality classes of domain coarsening. 
The coarsening dynamics of a nonconserved order parameter,
as in ferromagnetic Ising models and certain liquid-crystal
systems~\cite{Allen1979a,Humayun1991a,Arenzon2007a,Sicilia2008a,Almeida2021a},
yields $z=2$, whereas that of a conserved order parameter,
as in alloy systems~\cite{Lifshitz1961a,Wagner1961a,Huse1986a,Gunton1990a,Sun2018a}, yields $z=3$.
These two cases correspond to models A and B, respectively, in the classification of Ref.~\cite{Hohenberg1977a}.
In binary fluids, described by model H, the conserved order parameter is coupled to hydrodynamic flow.
The resulting domain coarsening is characterized by $z=1$ in the viscous hydrodynamic regime~\cite{Siggia1979a,Guenoun1987a,Bouttes2014a,Bouttes2015a,Das2023a} and $z=3/2$ in the inertial hydrodynamic regime~\cite{Furukawa1985a,Furukawa2000a,Kendon2001a}.

Over the past several decades, domain coarsening in quantum fluids has attracted growing attention~\cite{Mukerjee2007a,Takeuchi2012a,Kudo2013a,Hofmann2014a,Williamson2016a,Bourges2017a,Symes2017a,Kulczykowski2017a,Comaron2019a,Kang2019a,Kang2020a,Groszek2021a,Singh2023a,Huh2024a,Rabga2024a,Lee2024a,Ito2025a,Gliott2025a}.
Numerical and theoretical studies have demonstrated that phase-separating binary Bose-Einstein condensates (BECs) exhibit a dynamic exponent $z=3/2$~\cite{Hofmann2014a,Singh2023a,Ito2025a,Gliott2025a}.
More recently, phase separation induced by a sudden change of the quadratic Zeeman shift in a ferromagnetic spin-1 BEC has been found to exhibit an exponent consistent with $z=3/2$~\cite{Huh2024a}, in agreement with earlier numerical simulations~\cite{Kudo2013a,Williamson2016a}.
Since quantum fluids are inviscid, their domain coarsening after phase separation can be considered to belong to a binary-fluid universality class in the inertial hydrodynamic regime, where viscosity is negligible.

In immiscible binary BECs, it has been suggested that the quantum Kelvin--Helmholtz instability (KHI), by which fluttering interfaces emit quantum vortices~\cite{Takeuchi2010a}, plays a crucial role in the late-time dynamics after phase separation~\cite{Ito2025a}.
On the other hand, the quantum KHI in ferromagnetic spin-1 BECs has been demonstrated experimentally~\cite{Huh2025a} as well as by numerical simulation~\cite{Takeuchi2022a}, resulting in the emergence of spin singularities inside anomalous vortex-skyrmions, called eccentric fractional skyrmions (EFSs), and within interfaces between two immiscible superfluid components with opposite spins.
These studies imply that the existence of the Zeeman $m=0$ component within the interfaces, which is absent in binary BECs, can play an important role in causing the singularities in the late-time dynamics.
Although the domain coarsening in ferromagnetic spin-1 BECs has been investigated~\cite{Kudo2013a,Williamson2016a,Williamson2016b,Williamson2017a,Bourges2017a,Huh2024a}, the contribution of the Zeeman $m=0$ component has not received attention.
Previous theoretical studies have explained the dynamic exponent in terms of the motion of domain walls (DWs)
or other topological defects under the assumption of uniform tension~\cite{Bray1994a,Gliott2025a}.
However, the interfacial singularities make it explicitly non-uniform.
The existence of the singularities could break the binary-fluid universality in the ferromagnetic superfluids.
Or, would this universality still hold even in the presence of such singularities?

\begin{figure*}[t]
    \centering
    \includegraphics[width=1.0\linewidth]{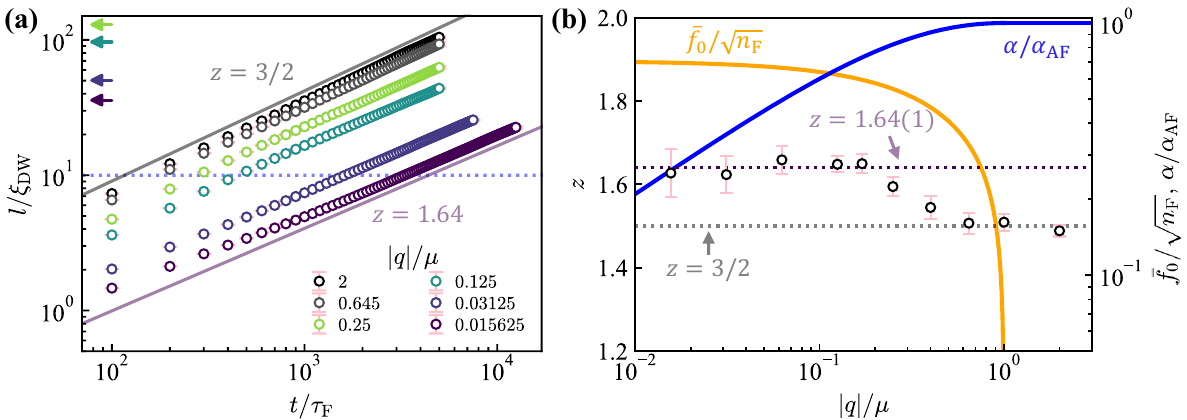}
    \caption{Crossover between two different universality classes.  
    (a) Time evolution of the characteristic length scale \(l=\pi/k_1\), rescaled by the DW thickness \(\xi_{\mathrm{DW}}\) given by Eq.~\eqref{Dwthickness}. Time is normalized by \(\tau_{\mathrm F}=\hbar/(\mu-q)\). 
    The dotted line indicates \(l/\xi_{\mathrm{DW}}=10\), while the colored arrows indicate \(L/(10\xi_{\mathrm{DW}})\) for the system size \(L\).
    (b) Dynamic exponent $z$ as a function of the normalized quadratic Zeeman shift $|q|/\mu$. 
    The orange and blue solid lines show the maximum amplitude $\bar f_0$ of the Zeeman $m=0$ component in the DW core and the DW tension $\alpha$, respectively. For $-\mu<q<0$, both quantities are calculated from Eq.~\eqref{BAcore}. For $q\leq -\mu$, $\bar{f}_0=0$ and $\alpha=\alpha_{\rm AF}$.
    They are normalized by the square root of the ground-state density, $\sqrt{n_\mathrm F}$, and the tension $\alpha_\mathrm{AF}=\tfrac{2}{3}(\mu-q)n_\mathrm F\xi_\mathrm F$ of an AF-core DW \cite{Takeuchi2022a}.    
    Each exponent is obtained by a linear fit in the region \(10\xi_{\mathrm{DW}}<l<L/10\). 
    Ensemble averages are taken over at least 10 realizations for each \(q\), with error bars shown for each data point. 
    The value \(z=1.64(1)\) is obtained by averaging the five ensemble-averaged values for \(|q|/\mu\le0.17\),
    where the number in parentheses denotes the standard deviation among these five values.}
    \label{fig:1}
\end{figure*}

In this Letter, to answer this question, we numerically investigate domain coarsening of ferromagnetic spin-1 BECs.
Our setup combines two phenomena demonstrated in recent experiments~\cite{Huh2024a,Huh2025a}: domain coarsening and the emergence of interfacial singularities.
Our numerical simulations reveal anomalous domain coarsening characterized by the dynamic exponent $z=1.64(1)$ in the presence of interfacial singularities, which clearly differs from $z=3/2$.
We also find that such singularities evolve and maintain their statistical similarities during domain coarsening.
These results suggest a distinct universality class of domain coarsening associated with interfacial singularities.

{\it Exact solutions of magnetic domain walls.---}
First, we formulate the two types of domain walls that play a crucial role in our system.
We begin with the Gross-Pitaevskii (GP) model for spin-1 BECs by introducing the macroscopic wave functions $\vec\varPsi=[\varPsi_1,\,\varPsi_0,\,\varPsi_{-1}]^\mathrm T$~\cite{Kawaguchi2012a}.
The Lagrangian functional is given by 
$\mathcal{L} = \int d^2x (\sum_mi\hbar\varPsi_{m}^{*} \partial_t \varPsi_m - \mathcal{G})$ with $\mathcal{G}=\frac{\hbar^2}{2M}\sum_m|\nabla\varPsi_m|^2+\mathcal{U}$ and
\begin{align} \label{Lagrangian}
    \mathcal{U} = \frac{c_n}{2}n^2 - \mu n +\frac{c_s}{2}\bm{s}^2 + \vec{\varPsi}^{\dagger}q\check{\sigma}^2_z\vec{\varPsi}.
\end{align}
Here, we use the density $n={\vec\varPsi}^\dagger\vec\varPsi$ and the spin density $\bm{s}=[s_x,s_y,s_z]^\mathrm T=\vec\varPsi^\dagger\check{\bm{\sigma}}\vec\varPsi$ with the spin-1 matrices $\check{\bm{\sigma}}=[\check{\sigma}_x,\check{\sigma}_y,\check{\sigma}_z]^\mathrm T$.
$M$ is the atomic mass, $\mu$ is the chemical potential, and $c_n$ and $c_s$ are the density and spin interaction coefficients, respectively. 
The ferromagnetic (F) phase is realized for a negative quadratic Zeeman shift $q<0$ and ferromagnetic interaction $-c_n<c_s<0$. 
Here, we set $c_s/c_n=-1/2$ to model $^7$Li atomic gases~\cite{Huh2020a,Huh2024a,Huh2025a}.
In the F phase, a discrete symmetry is spontaneously broken and its ground state possesses a longitudinal magnetization $s_z=\pm n_\mathrm F$ with the ground-state density $n_\mathrm F\equiv (\mu-q)/(c_n+c_s)$.

Magnetic DWs are stable topological solitons in the F phase and are classified into two types according to their internal structures: antiferromagnetic (AF)-core and broken-axisymmetry (BA)-core DWs.
AF-core DWs are realized for $q<-\mu$ and have no population of the Zeeman $m=0$ component at the DW core.
The exact solutions for the Zeeman $m=\pm1$ components are known to be proportional to $1\pm\tanh(x/\xi_\mathrm{DW})$~\cite{Indekeu2015a,Takeuchi2022a}.
Here $x$ indicates the coordinate normal to the flat DW and $\xi_\mathrm{DW}$ is the DW thickness.
BA-core DWs are realized for $-\mu<q<0$ and have a finite $m=0$ population at the DW core.
Here we derive exact solutions for BA-core DWs from stationary GP equations in one dimension, following the method of Ref.~\cite{Liu2020a} (see Supplemental Material \cite{SM}\nocite{Busch2001} for details).
The exact solutions can be described by real functions $f_m$ as
\begin{align} \label{BAcore}
\begin{split}
        &f_{\pm 1}(x) = \frac{\sqrt{n_\mathrm F}}{2}\left[1\pm\tanh\left(\frac{x}{\xi_\mathrm{DW}}\right)\right] ,\\
        &f_0(x)       = \sqrt{\left(\frac{1}{2}+\frac{q}{\mu-q}\right)n_\mathrm F}\,\mathrm{sech}\left(\frac{x}{\xi_\mathrm{DW}}\right).
\end{split}
\end{align}
The DW solutions of two distinct core structures yield a continuous transition at $q=-\mu$, consistent with the previous numerical result~\cite{Takeuchi2022a}.
The DW thickness $\xi_\mathrm{DW}$ for each type of DW can be written as
\begin{align} \label{Dwthickness}
\begin{split}
\xi_\mathrm{DW}(q) =
    \begin{cases}
        \hbar/\sqrt{M(\mu-q)},  & q\leq -\mu \\ 
        \hbar/\sqrt{2M|q|},     & -\mu<q<0.
    \end{cases}
\end{split}
\end{align}
Here, we denote the thickness of an AF-core DW as $\xi_\mathrm F\equiv \hbar/\sqrt{M(\mu-q)}$.

{\it Anomalous dynamic exponent.---}
Here, we numerically demonstrate that, in the weak-quench regime, the domain coarsening can show a dynamic exponent different from that reported in previous studies~\cite{Hofmann2014a,Singh2023a,Ito2025a,Gliott2025a,Kudo2013a,Williamson2016a,Huh2024a}.
Such a non-equilibrium state is realized when $q$ is quenched to a value above the phase transition point $q=-\mu$ between the BA- and AF-core DWs and close to zero,
which is a parameter regime that had been overlooked in the literature.

We performed two-dimensional numerical simulations under periodic boundary conditions.
The numerical scheme is similar to that in previous studies~\cite{Takeuchi2015a,Takeuchi2018a,Takeuchi2022a,Ito2025a}.
We prepare a homogeneous polar state $\vec{\varPsi}=\sqrt{n_\mathrm F}(0,1,0)^\mathrm T$ as the initial state and evolve it from $t=0$ for various values of $q$.
Small-amplitude random seeds are added to the initial state to trigger the phase separation~\cite{SM}.

Figure~\ref{fig:1}(a) shows the time evolution of the mean domain size $l$ for several typical values of $q$.
We define $l=\pi/k_1$ with the first moment of the structure factor of longitudinal magnetization, given by $k_1=\int kS(k)dk/\int S(k)dk$.
Here, the structure factor is calculated by $ S(k,t)=\langle |\hat s_z(\bm k,t)|^2\rangle$ with $k=|{\bm k}|$,
where $\hat s_z(\bm k,t)=\int s_z(\bm r,t)e^{-i\bm k\cdot\bm r}d^2r$ is the Fourier transform of the longitudinal magnetization $s_z$ and $\langle \dots \rangle$ denotes the angular average with respect to the wave vector $\bm k$.
The exponents are carefully obtained by a linear fit on a log-log scale,
using the data points within the region where $l$ is sufficiently smaller than the system size $L$ and larger than the domain wall thickness $\xi_\mathrm{DW}$; $10\xi_\mathrm{DW}<l<L/10$.
We take the ensemble averages from at least 10 realizations for each value of $q$.

\begin{figure}[t]
    \centering
    \includegraphics[width=1.0\linewidth]{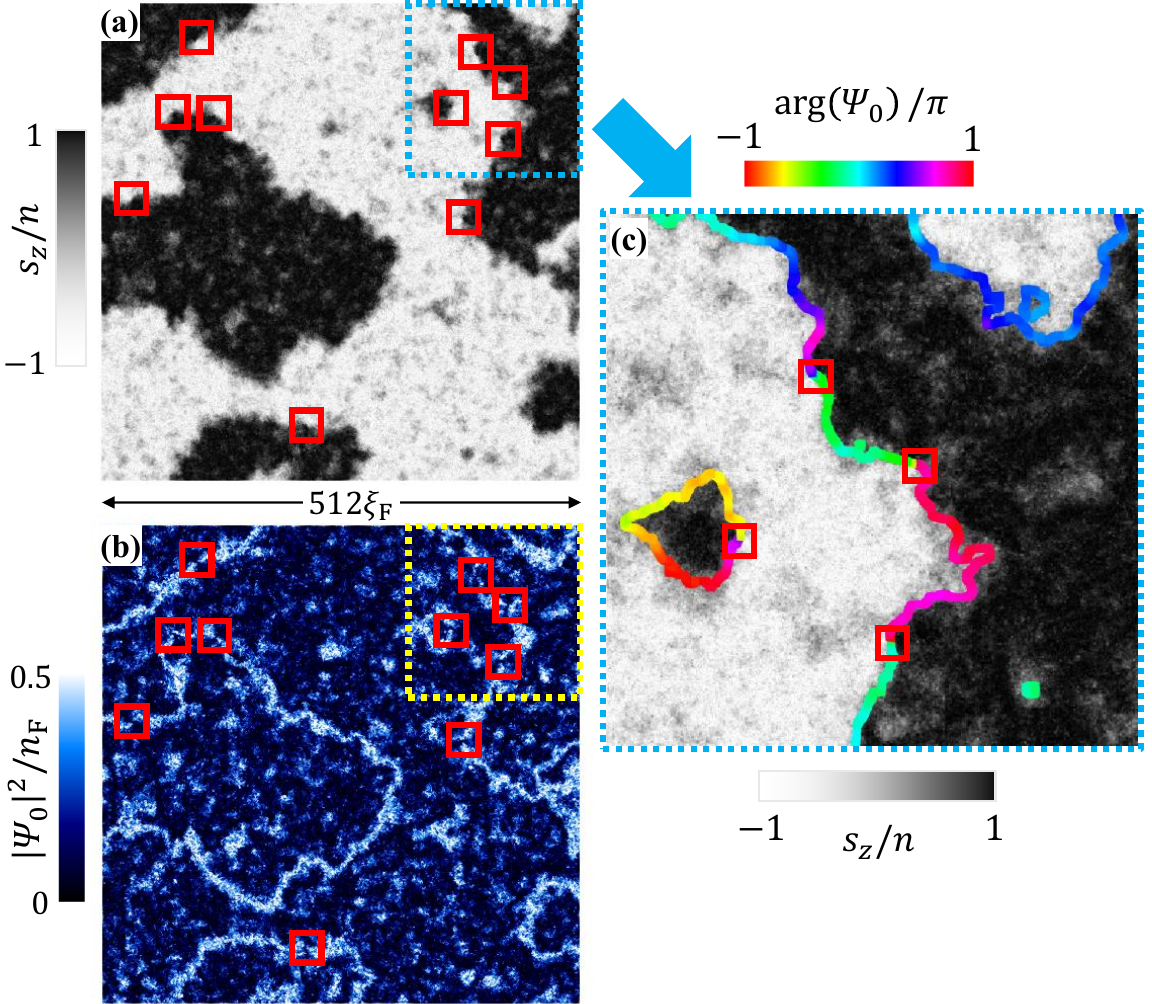}
    \caption{Typical domain pattern with interfacial singularities during domain coarsening.
    Spatial distributions of (a) the longitudinal magnetization and (b) the density of the $m=0$ component at $t/\tau_\mathrm{F}=11300$ for $|q|/\mu=0.015625$ in the weak-quench regime.
    The locations of interfacial singularities are indicated by the red boxes.
    (c) An enlarged view of a region in (a), with the phase of the $m=0$ component visualized along DWs.
    See Supplemental Material~\cite{SM} for videos corresponding to panels (b) and (c).
    }
    \label{fig:2}
\end{figure}

It is found that the dynamic exponent $z$ changes continuously as $q$ exceeds the critical point at $q=-\mu$ of the DW-core transition, eventually converging to $z=1.64(1)$.
This is our main result.
Figure~\ref{fig:1}(b) shows the exponent $z$ as a function of $q$.
In the strong-quench regime ($|q|/\mu\gtrsim0.4$), where the $m=0$ population at the DW core is zero or small,
our results are consistent with the dynamic exponent $z=3/2$ of the inertial hydrodynamic regime,
in agreement with previous studies~\cite{Kudo2013a,Williamson2016a,Huh2024a}.
In the weak-quench regime, as $q$ approaches zero from below,
the $m=0$ population increases and $z$ gradually approaches a limiting value.
For reference, Fig.~\ref{fig:1}(b) also shows the normalized peak
amplitude $\bar f_0/\sqrt{n_{\mathrm F}}$ of the $m=0$
component obtained from Eq.~\eqref{BAcore}.
The asymptotic value $z=1.64(1)$ is determined by averaging the five exponents obtained for $|q|/\mu\leq0.17$.

\begin{figure}[t]
    \centering
    \includegraphics[width=1.0\linewidth]{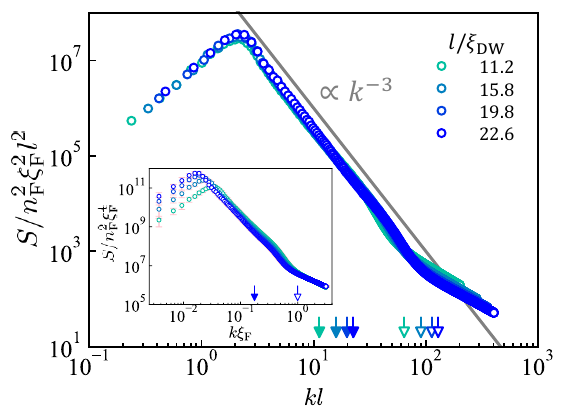}
    \caption{Dynamic scaling plots for the structure factor of longitudinal magnetization in the presence of interfacial singularities for $|q|/\mu=0.015625$.
    The solid line proportional to $k^{-3}$ represents Porod's law.
    The filled (open) arrows indicate the scales characterizing the DW thickness $\xi_\mathrm{DW}$ (the singularity size $\xi_s$). 
    The inset shows the structure factor for different times before rescaling.}
    \label{fig:3}
\end{figure}

Our results cannot be explained by existing theories.
A theoretical study shows that the phase-separating binary superfluid exhibits domain growth with $l(t)\sim (\alpha/\rho)^{1/3}\,t^{2/3}$~\cite{Gliott2025a}, where $\alpha$ and $\rho$ are the surface tension of a DW and the mass density of the fluid, respectively.
In other words, the dynamic exponent does not depend on the tension of topological defects or the internal structure of the DW core.
This conclusion is generally applicable to different symmetry-broken systems according to the conventional phase ordering kinetics~\cite{Bray1994a}.
The tension of a DW is analytically computed and plotted in Fig.~\ref{fig:1}(b),
in agreement with the numerical result~\cite{Takeuchi2022a}.
The claim that the dynamic exponent is independent of tension is also supported by the fact that, even though $z$ converges, the DW tension $\alpha$ still depends on $q$.
In that case, what causes the dynamic exponent to change?

{\it Dynamic scaling including interfacial singularities.---}
To understand what happens in the weak-quench regime, we see the spatial distributions of spin components.
Figure~\ref{fig:2} shows typical snapshots of the spatial distributions of $s_z$ (a) and $|\varPsi_0|^2$ (b) in the weak-quench regime with $|q|/\mu=0.015625$.
In this regime, we can find interfacial singularities as indicated by the red boxes in these figures.
Such singularities have been found in recent studies~\cite{Takeuchi2022a,Huh2025a} and emerge due to the quantum KHI in the presence of the relative velocity between the Zeeman $m=\pm1$ components along the BA-core DW.
A singularity is nucleated by locally forming the AF-core DW,
where the spin density vanishes.
The phase of $\varPsi_0$ changes rapidly by $\sim \pi$ across a singularity as shown in Fig.~\ref{fig:2}(c), consistent with the predicted behavior of a singularity within an EFS~\cite{Takeuchi2022a}.
The size of a singularity is characterized by the spin healing length $\xi_s\equiv\hbar/\sqrt{M|c_s|n_\mathrm F}$.
In the strong-quench regime, the population of the $m=0$ component becomes very small, making it difficult to identify interfacial singularities reliably.

\begin{figure}[t]
    \centering
    \includegraphics[width=1.0\linewidth]{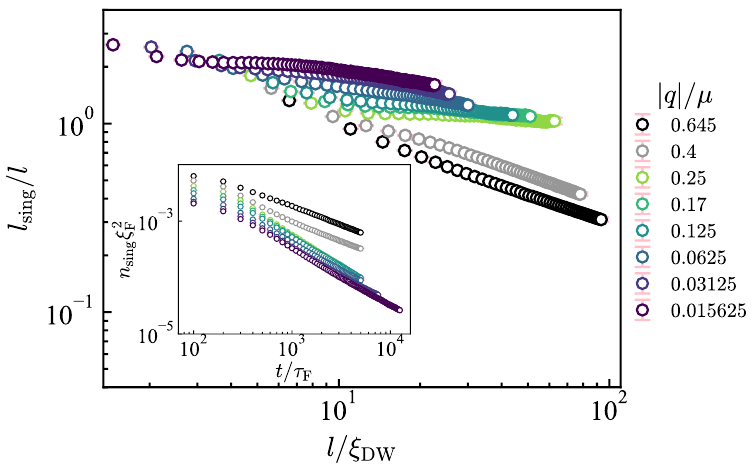}
    \caption{Dynamic scaling of the spatial distribution of interfacial singularities.
    The ratio $l_\mathrm{sing}/l$ as a function of $l/\xi_\mathrm{DW}$ for various values of $q$.
    Here, $l_\mathrm{sing}\equiv n_\mathrm{sing}^{-1/2}$ is the characteristic spacing between interfacial singularities.
    The inset shows the time evolution of the number density $n_\mathrm{sing}$ for various $q$.
    Error bars of ensemble averages are shown for each data point for both plots.
    }
    \label{fig:4}
\end{figure}

Finally, we test whether dynamic scaling holds in the presence of interfacial singularities.
First, we investigated the time evolution of the structure factor $S(k,t)$ of longitudinal magnetization $s_z$.
We assume that the spatial pattern is characterized by $l$ in the presence of singularities as in Refs.~\cite{Bray1994a,Williamson2016a,Huh2024a} and rescale $S(k,t)$ as $S(k,t)/l(t)^2$ at late times for $q/\mu=-0.015625$ in Fig.~\ref{fig:3}.
The rescaled plots seem to collapse onto a time-independent universal function for $k \lesssim \xi_s^{-1}$, corresponding to the singularity size.
While the Porod law $\propto k^{-3}$~\cite{Bray1994a} holds well in the regime between $l^{-1}$ and $\xi_{\rm DW}^{-1}$, there appears to be a slight deviation from this law between $\xi_{\rm DW}^{-1}$ and $\xi_s^{-1}$.
This suggests that dynamic scaling persists down to the {\it submicroscopic} scale $\xi_s$ of interfacial singularities, which is much smaller than the {\it microscopic} scale $\xi_{\rm DW}$,
despite the slight deviation from Porod's law.
This claim is partly supported by the observation that the structure factor $S(k,t)$ before rescaling shows almost no time dependence only at scales smaller than $\xi_s$ [see the inset in Fig.~\ref{fig:3}].

To verify the dynamic scaling law including singularities in a more direct way,
we evaluate the time evolution of the number of singularities.
We identified singularities at locations along DWs
where the density $|\varPsi_0|^2$ is depleted and the phase $\arg(\varPsi_0)$ exhibits a jump of approximately $\pi$.
The former criterion corresponds to the vanishing of the spin density at a singularity,
while the latter corresponds to the reversal of the transverse magnetization across the singularity [see Fig.~\ref{fig:2}(c)].
Details, such as the quantitative criteria for identifying singularities, are provided in Ref.~\cite{SM}.

The time evolution of the number density $n_\mathrm{sing}$ of interfacial singularities is detected by this method for various $q$ (Fig.~\ref{fig:4}).
In the weak-quench regime, the ratio $l_{\mathrm{sing}}/l$ is nearly time independent at late times.
This result implies that the number of singularities in the characteristic domain area remains constant.
In other words, the spatial distribution of interfacial singularities also exhibits dynamic scaling.
This is in contrast to the behavior for the strong-quench regime.
This behavior is attributed to the detection of non-physical {\it ghost} singularities arising from phase fluctuations of the $m=0$ component,
which become significant as its population decreases with increasing $|q|$.

{\it Conclusion.---}
We numerically investigated the domain coarsening of ferromagnetic spin-1 BECs after a ferromagnetic transition. 
The dynamic exponent in the weak-quench regime is estimated to be $z=1.64(1)$ (Fig.~\ref{fig:1}), where interfacial singularities exist along DWs (Fig.~\ref{fig:2}).
The estimated exponent is clearly different from $z=3/2$, the value characteristic of the inertial hydrodynamic regime of binary fluids.
Our analysis of the time evolutions of the structure factor (Fig.~\ref{fig:3}) and the number density of singularities (Fig.~\ref{fig:4}) shows that dynamic scaling laws hold even on the submicroscopic scale of the singularity size $\xi_s$.
These results suggest that the domain coarsening with interfacial singularities in the weak-quench regime belongs to a universality class distinct from those described by the conventional phase ordering kinetics.
This phenomenon can be verified in ferromagnetic spin-1 BECs such as $^7$Li atomic gases by combining the techniques used in the experiments~\cite{Huh2020a,Huh2024a,Huh2025a}.

\section*{Acknowledgments}
We thank Jae-yoon Choi for valuable discussions about the manuscript.
R. I. is supported by JST SPRING, Grant No. JPMJSP2139.
H. T. is supported by JSPS KAKENHI Grant Nos. JP23K20228 and JP26K00640 and by JST PRESTO Grant No. JPMJPR23O5, Japan.
\bibliography{cite}

\clearpage
\onecolumngrid

\section*{Supplemental Material}
This Supplemental Material provides additional details supporting the results presented in the main text.
Section I derives the exact solution for a BA-core domain wall (DW).
We use this solution to determine the DW thickness and the surface tension shown in Fig.~1(b) of the main text.
Section II describes the numerical procedure used for the domain-coarsening simulations.
Section III explains how we identified interfacial singularities for the analysis presented in Fig.~4 of the main text.
Section IV presents additional results for various values of the quadratic Zeeman shift $q$.
Supplementary videos showing the time evolution of domain patterns are available \href{https://www.youtube.com/playlist?list=PLCUna_nl7yIA}{here}.

\section{Exact solution for a BA-core DW}
In the main text, we use the exact solution for a BA-core DW to determine the DW thickness $\xi_{\rm DW}$ and the DW surface tension shown in Fig.~1(b).

We consider a one-dimensional stationary state and choose the spin orientation such that $(s_{x} ,s_{y}) = ( s_{\bot}, 0)$ without loss of generality.
The GP equations derived from the Lagrangian given in the main text reduce to
\begin{align*}
    &\left( -\frac{\hbar ^{2} \nabla ^{2}}{2M} +c_{n} n -\mu\right) f_{0} +\frac{c_{s}}{\sqrt{2}} s_{\bot}( f_{1} +f_{-1}) = 0,\\
    &\left( -\frac{\hbar ^{2} \nabla ^{2}}{2M} +c_{n} n\pm c_{s} s_{z} - \mu +q \right) f_{\pm 1} +\frac{c_{s}}{\sqrt{2}} s_{\bot} f_{0} = 0 .
\end{align*}
Here, we assume real-valued wave functions $f_0,\,f_{\pm 1}$~\cite{Liu2020a}.
We introduce the transformed wave functions
\begin{equation}\label{eq:Phi_pm0}
    ( \varPhi _{0} ,\varPhi _{\pm }) =\left( f_{0} ,\frac{f_{1} \pm f_{-1}}{\sqrt{2}}\right).
\end{equation}
The particle and spin densities are then expressed as
\begin{align*}
    &n = f_{1}^{2} +f_{0}^{2} +f_{-1}^{2} = \varPhi _{0}^{2} +\varPhi _{+}^{2} +\varPhi _{-}^{2} ,\\
    & ( s_{\bot } ,s_{z}) = ( 2\varPhi _{+} \varPhi _{0} ,2\varPhi _{+} \varPhi _{-} ) .
\end{align*}

Setting $c_s=-c_n/2$ to model $^7$Li atoms, we rewrite the stationary GP equations as
\begin{align*}
    &\left[ -\frac{\hbar ^{2}}{2M}\frac{d^{2}}{dx^{2}} -\mu +c_n(\varPhi _{0}^{2}  +\varPhi _{-}^{2})\right] \varPhi _{0} = 0 ,\\
    &\left[ -\frac{\hbar ^{2}}{2M}\frac{d^{2}}{dx^{2}}-  \mu +q +c_n\varPhi _{+}^{2} \right] \varPhi _{+} = 0,\\
    &\left[ -\frac{\hbar ^{2}}{2M}\frac{d^{2}}{dx^{2}}-  \mu +q +c_n(\varPhi _{0}^{2}  +\varPhi _{-}^{2}) \right] \varPhi _{-} = 0.
\end{align*}
The second equation, which governs $\varPhi_+$, is decoupled
from the equations for $\varPhi_0$ and $\varPhi_-$.
Although this nonlinear Schrödinger equation admits a dark soliton
solution, we choose the spatially uniform solution
$\varPhi_+=\sqrt{n_\mathrm F/2}$.
Exact solutions of the coupled nonlinear equations for
$\varPhi_0$ and $\varPhi_-$ are already known~\cite{Busch2001}.
Combining these results, we obtain
\begin{align*}
        \varPhi _{0} & = \bar f_0\,\mathrm{sech}\left( \frac{x}{\xi_\mathrm{DW}}\right) ,\\
        \varPhi _{+} & = \sqrt{\frac{n_{\mathrm F}}{2}} ,\\
        \varPhi _{-} & = \sqrt{\frac{n_{\mathrm F}}{2}}\tanh\left( \frac{x}{\xi_\mathrm{DW}}\right),
\end{align*}
where
\begin{equation*}
    \bar f_0 = \sqrt{\left(\frac{1}{2}+\frac{q}{\mu-q}\right)n_\mathrm F}
\end{equation*}
and
\begin{equation*}
    \xi_\mathrm{DW}=\frac{\hbar}{\sqrt{2M|q|}} \quad (-\mu<q<0).
\end{equation*}
Substituting these expressions into Eq.~\eqref{eq:Phi_pm0},
we obtain the exact solution for a BA-core DW,
\begin{align}\label{eq:exactBA}
    \begin{split}
            & f_{0}(x) =\bar f_0\,\mathrm{sech}\left( \frac{x}{\xi_\mathrm{DW}}\right) ,\\
            & f_{\pm 1}(x) =\frac{\sqrt{n_\mathrm{F}}}{2}[ 1\pm \tanh\left( \frac{x}{\xi_\mathrm{DW}}\right)].
    \end{split}
\end{align}

From these solutions, we obtain the surface tension of a BA-core DW,
\begin{align}
    \alpha &= \frac{\hbar^2}{M}\sum_m\int_{-\infty}^{\infty} dx\left(\frac{df_m}{dx}\right)^2 \notag \\
           &=\frac{\hbar ^{2} n_\mathrm{F}}{M\xi_\mathrm{F}}\left( 1+\frac{2}{3}\frac{q}{\mu -q}\right)\sqrt{\frac{-2q}{\mu -q}},
\end{align}
which is shown in Fig.~1(b) of the main text.

\section{Numerical methods}
Here we describe the simulations used to investigate the domain-coarsening dynamics presented in the main text.
We solve the spin-1 GP equations numerically on a two-dimensional
square lattice using the Crank--Nicolson method with periodic
boundary conditions.
The grid spacing is $\Delta x=\Delta y=0.5\xi_\mathrm F$,
and there are $L/\Delta x=4096$ grid points in each spatial direction.

To trigger the dynamical instability leading to phase separation,
we add white noise of amplitude $\delta=0.01\sqrt{n_\mathrm F}$
to the initial polar state
$\vec{\varPsi}=\sqrt{n_\mathrm F}(0,1,0)^\mathrm T$,
where $n_\mathrm F=(\mu-q)/(c_s+c_n)$.
After the quench, the initial domain pattern with characteristic length
$l_0\equiv\pi\sqrt{\frac{\mu-q}{2(\mu-2q)}}\xi_\mathrm{F}$
emerges at time $\tau_0\equiv(\tau_\mathrm F/2)\ln(n_\mathrm F/\delta^2)$.
Here, $\xi_\mathrm{F}=\hbar/\sqrt{M(\mu-q)}$ and
$\tau_\mathrm{F}=\hbar/(\mu-q)$.
We obtained at least 10 realizations for each value of the quadratic Zeeman shift $q$.

\section{Detection of interfacial singularities on domain walls}
We detected interfacial singularities using the following procedure.
\begin{enumerate}
    \item Apply a Gaussian filter to the wave function of each component.
    \item Identify DWs from sign changes in the longitudinal magnetization and determine their connectivity.
    \item Evaluate the $m=0$ wave function along the DWs.
    \item Identify DW points at which the $m=0$ density is at or below
    a prescribed threshold as candidate points.
    \item Count each contiguous low-density interval as one interfacial
    singularity if the absolute value of the phase difference between
    the two points immediately outside the interval is greater than
    or equal to a prescribed threshold.
\end{enumerate}

The details of each step are described below.
First, a Gaussian filter (GF) with a width of $\xi_s$ was applied to the wave function $\varPsi_m$ of each
spin component to suppress spatial fluctuations on scales shorter than $\xi_s$.
Here, $\xi_s$ characterizes the size of an interfacial singularity.
For $c_s/c_n=-1/2$, as used in this work, $\xi_s=\xi_{\mathrm F}$.
The grid spacing is $\Delta x=\Delta y=0.5\xi_{\mathrm F}$.

The longitudinal magnetization was calculated from
the filtered wave functions as $\tilde{s}_z = |\tilde{\varPsi}_{+1}|^2-|\tilde{\varPsi}_{-1}|^2$.
Here, $\tilde{\varPsi}_m$ denotes the filtered wave function.
The midpoint of each grid edge across which $\tilde{s}_z$ changed sign was identified as a DW point,
and these points were connected within each grid cell.
When sign changes occurred on all four edges of a cell,
the pairing was determined using the average value of $\tilde{s}_z$ at the four cell corners.
Periodic boundary conditions were not imposed when constructing the DWs.

The $m=0$ wave function at each DW point was obtained by averaging the filtered complex wave functions
at the two endpoints of the corresponding grid edge:
\begin{equation*}
    \tilde{\varPsi}_{0,\mathrm{DW}}
    =\frac{
        \tilde{\varPsi}_0(\bm{r}_1)
        +\tilde{\varPsi}_0(\bm{r}_2)
        }{2}.
\end{equation*}
The density along the DW was defined as
$\tilde n_{0,\mathrm{DW}}=|\tilde{\varPsi}_{0,\mathrm{DW}}|^2$.
The density threshold was set to 20\% of the $m=0$ density at the DW core obtained by applying
the same GF to the exact solution for a uniform BA-core DW.
We denote this reference density by $\tilde n_{0,\mathrm{ref}}$.
We identified DW points satisfying
$\tilde n_{0,\mathrm{DW}}/\tilde n_{0,\mathrm{ref}} \leq 0.2$
as candidate points.

\begin{figure}[t]
    \centering
    \includegraphics[width=0.5\linewidth]{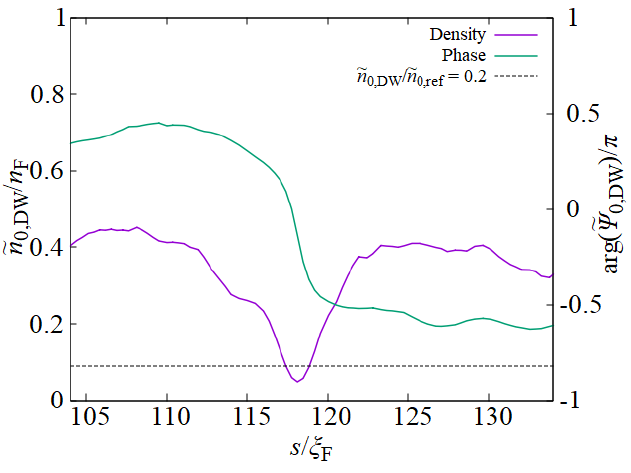}
    \caption{Density and phase profiles of the $m=0$ component along a DW for $|q|/\mu=0.015625$.
    Here, $s$ denotes the position along the DW.
    The dotted line indicates the threshold for the $m=0$ density.
    }
    \label{fig:SM_1}
\end{figure}

For each candidate interval, the two DW points
immediately outside the interval were denoted by A and B.
The $m=0$ wave functions at these points were denoted
by $\tilde{\varPsi}_\mathrm A$ and $\tilde{\varPsi}_\mathrm B$, respectively.
The phase difference was evaluated as
$\Delta\theta=\operatorname{arg}(\tilde{\varPsi}_\mathrm B \tilde{\varPsi}^{*}_\mathrm A)$.
An interval was identified as an interfacial singularity if $|\Delta\theta| \geq\pi/2$.

Figure~\ref{fig:SM_1} shows representative density and phase profiles of the $m=0$ component along a DW,
illustrating the prescribed density threshold and phase reversals associated with interfacial singularities.

Each candidate interval satisfying the phase-difference criterion was counted as one interfacial singularity.
The total number of interfacial singularities, $N_{\mathrm{sing}}$, was obtained by summing these counts over all DWs.
The number density of interfacial singularities is defined as $n_\mathrm{sing}=N_\mathrm{sing}/L^2$.

\begin{figure*}[t]
    \centering
    \includegraphics[width=0.9\linewidth]{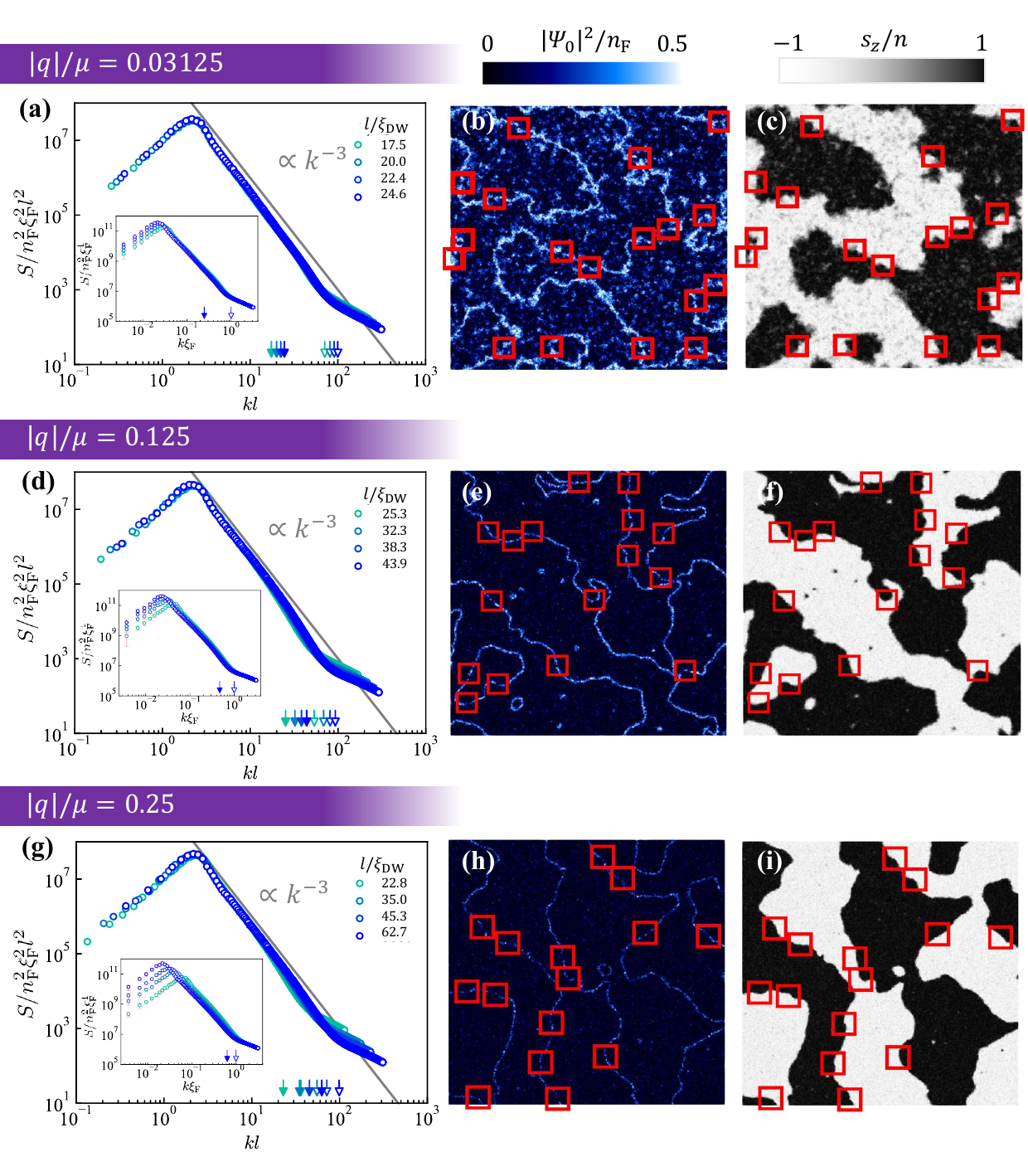}
    \caption{Dynamic scaling plots of the structure factor of
    the longitudinal magnetization [(a), (d) and (g)],
    and representative snapshots of the $m=0$ density
    [(b), (e) and (h)] and the longitudinal magnetization
    [(c), (f) and (i)] for different values of $q$ in the weak-quench regime.
    The solid line proportional to $k^{-3}$ represents Porod's law.
    The filled and open arrows indicate the wavenumbers
    $k=1/\xi_\mathrm{DW}$ and $k=1/\xi_s$, corresponding to the
    DW thickness and the size of interfacial singularities, respectively.
    The locations of interfacial singularities are indicated by the red boxes.
    Each snapshot covers a square region of size $512\xi_\mathrm F\times 512\xi_\mathrm F$ at the final time of the evolution.}
    \label{fig:SM_3}
\end{figure*}

\begin{figure*}[t]
    \centering
    \includegraphics[width=0.9\linewidth]{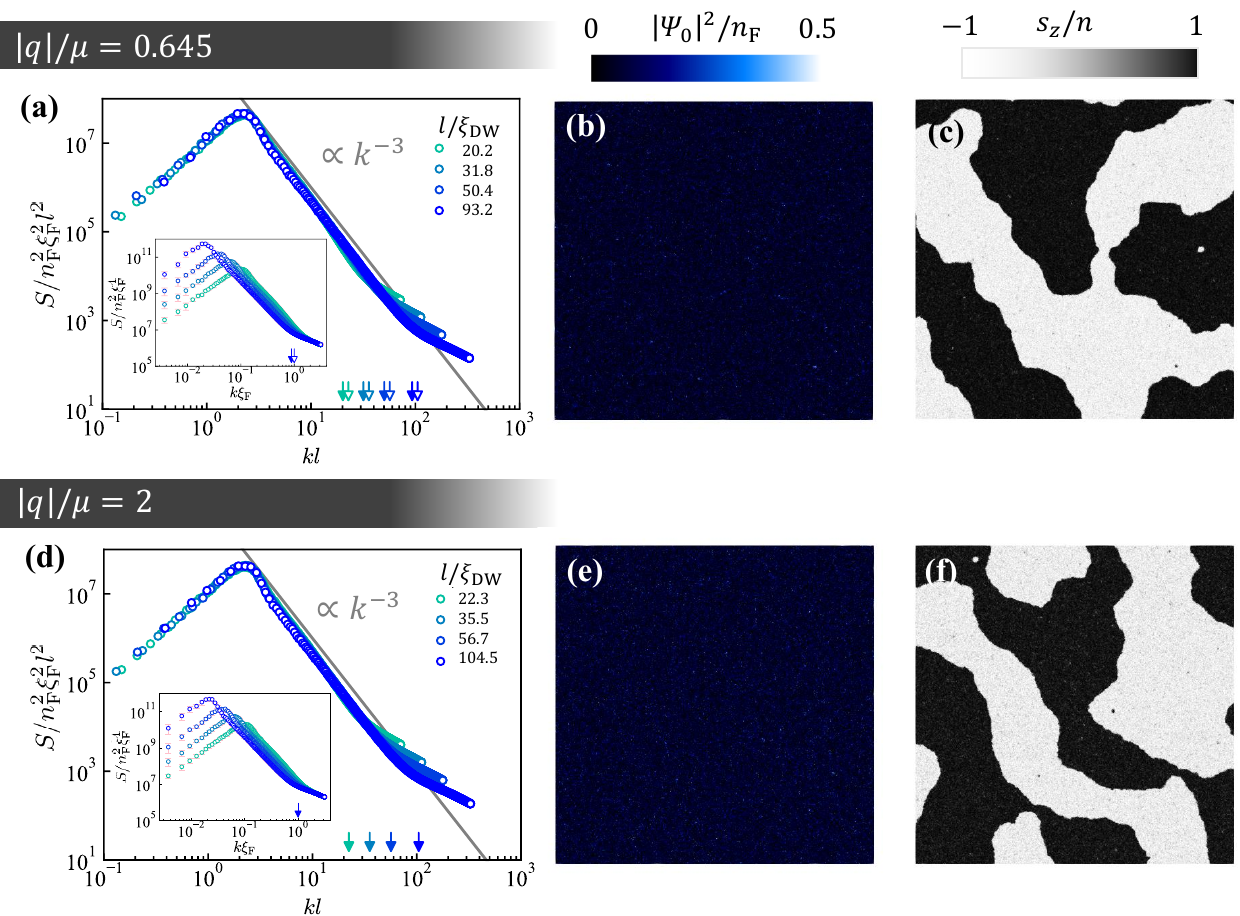}
    \caption{Dynamic scaling plots of the structure factor of
    the longitudinal magnetization [(a) and (d)],
    and representative snapshots of the $m=0$ density
    [(b) and (e)] and the longitudinal magnetization
    [(c) and (f)] for different values of $q$ in the strong-quench regime.
    The solid line proportional to $k^{-3}$ represents Porod's law.
    The filled and open arrows indicate the wavenumbers
    $k=1/\xi_\mathrm{DW}$ and $k=1/\xi_s$, corresponding to the
    DW thickness and the size of interfacial singularities, respectively.
    Each snapshot covers a square region of size $512\xi_\mathrm F\times 512\xi_\mathrm F$ at the final time of the evolution.}
    \label{fig:SM_2}
\end{figure*}

\section{Dynamic scaling for different quench strengths}
In this section, we show our numerical results for various values of $q$.

Figure~\ref{fig:SM_3} shows dynamic scaling plots of the structure factor and spatial distributions of the $m=0$ density and longitudinal magnetization in the weak-quench regime.
Throughout this regime, dynamic scaling appears to hold even on length scales smaller than the DW thickness.
A deviation from Porod's law is observed in the wavenumber range between $1/\xi_\mathrm{DW}$ and $1/\xi_s$ [Fig.~\ref{fig:SM_3}(a), (d) and (g)].
Structures corresponding to interfacial singularities
are also identified by the analysis described in Sec.~III, as indicated by the red boxes in the snapshots.

Figure~\ref{fig:SM_2} shows dynamic scaling plots of the structure factor and spatial distributions of the $m=0$ density and longitudinal magnetization in the strong-quench regime.
In this regime, the separation between the DW thickness $\xi_{\mathrm{DW}}$
and the size of an interfacial singularity $\xi_s$ becomes small.
The systematic deviation from Porod's law observed in the weak-quench
regime is no longer evident [Fig.~\ref{fig:SM_2}(a) and (d)].
During the nonequilibrium dynamics, the density of the $m=0$ component is very small, and no clear
structures of interfacial singularities are visible
in the snapshots~[Fig.~\ref{fig:SM_2}(b) and (e)].
Consequently, the analysis yields numerous spurious
singularity detections, which are reflected in
the decay of $l_{\mathrm{sing}}/l$ with increasing $l$ shown in Fig.~4 of the main text.
For $|q|/\mu\geq1$, however, the reference DW-core
density $\tilde{n}_{0,\mathrm{ref}}$ vanishes,
and no singularity analysis was performed.


\end{document}